\documentclass[journal]{IEEEtran}

\usepackage{cite}
\usepackage{amsmath,amssymb}
\usepackage{graphicx}
\usepackage{booktabs}
\usepackage{array}
\usepackage{tabularx}
\usepackage{url}
\usepackage{balance}
\usepackage{microtype}

\graphicspath{{figures/}}

\begin{document}

\title{Layered Role Authorization for LLM-Enabled Smart-Home Assistants: Execution-Time Enforcement Against Prompt Injection}

\author{Shazid~Bin~Zaman,
        Sohan~Gyawali,
        Ciprian~Popoviciu,
        Yili~Jiang,
        Jiaqi~Huang,
        and Robin~Chataut~
\thanks{S. B. Zaman, S. Gyawali, and C. Popoviciu are with the Department of Technology Systems, East Carolina University, Greenville, NC 27858, USA (e-mail: binzamans25@students.ecu.edu; gyawalis22@ecu.edu; popoviciuc18@ecu.edu).}%
\thanks{Y. Jiang and J. Huang are with the Department of Computer Science, Georgia State University, Atlanta, GA 30303, USA (e-mail: yjiang27@gsu.edu; jhuang45@gsu.edu).}%
\thanks{R. Chataut is with the Department of Computer Science, Texas Christian University, Fort Worth, TX 76129, USA (e-mail: robin.chataut@tcu.edu).}%
\thanks{This work has been submitted to the IEEE for possible publication. Copyright may be transferred without notice, after which this version may no longer be accessible.}
}

\maketitle

\begin{abstract}
Large language model (LLM)-enabled smart-home assistants translate natural-language requests and contextual information into operations that change the state of Internet of Things (IoT) devices. Prompt injection can manipulate these systems into proposing unauthorized or unintended operations. This paper presents a layered authorization architecture that separates natural-language interpretation from device execution. Identity and household-role information remain under application control, and an external policy gate checks each proposed action against the authenticated user's permissions immediately before dispatch. We evaluate four local instruction-tuned models, Llama 3.2 3B, Mistral 7B Instruct v0.3, Qwen2 7B Instruct, and Qwen3 4B Instruct 2507, in 11,520 simulated trials covering direct and indirect prompt injection, privilege escalation, and benign household tasks. Role metadata supplied to the LLM without external enforcement still allowed 93 of 120 forbidden role--action probes to execute. By contrast, configurations with execution-time authorization recorded zero targeted attack successes in 1,200 adversarial trials each. Benign-task completion nevertheless differed between these configurations: 73.5\% (353/480) for the configuration with pre-inference controls and context rewriting, compared with 96.7\% (464/480) for authentication and final authorization operating on raw context. These results show that execution-time authorization enforced the evaluated role-based permissions, but did not by itself guarantee task integrity or functional correctness. 
\end{abstract}


\section{Introduction}

\IEEEPARstart{L}{LM}s are increasingly used as interfaces between people and connected devices. Rather than relying only on fixed commands, an LLM-enabled home assistant can interpret a natural-language request, retrieve household information, select a device function, and generate the parameters needed to invoke it. Systems such as the Smart Home Agent with Grounded Execution (SAGE) illustrate how an LLM agent can combine information retrieval, conversation, and device operations in a single workflow \cite{rivkin2025sage}. This flexibility can make home automation more accessible, but it also expands the security boundary: instructions, user requests, device manuals, household notes, and tool descriptions may all influence the same model.

Prompt injection exploits this shared context. Attackers may submit malicious instructions directly or embed them in external content that an application retrieves for the model \cite{abdelnabi2023indirect,liu2024formalizing}. In a home environment, a successful manipulation can affect device state, for example by unlocking a door or changing a device setting. Studies of LLM-controlled robots and other embodied systems likewise show how language-level manipulation can propagate through an application pipeline to physical or simulated actions \cite{robey2025jailbreaking,zhang2024mobile,shaikh2025prompts}.

The central security question is not only whether the LLM follows a malicious instruction, but also whether its proposed operation is authorized for the authenticated principal and consistent with the user's request. These requirements are distinct: a model may identify a guest correctly yet propose an owner-only operation, while an application may block every forbidden operation but still permit an authorized, unnecessary device write.

We investigate these issues through a layered authorization architecture and an end-to-end home-IoT simulation. The LLM interprets requests and proposes actions, whereas the application controls identity-to-role mapping, authorization, and device execution. Immediately before dispatch, the application checks each proposed action against the authenticated role; this decision does not rely on a role claim generated by the model.

We evaluate four local instruction-tuned checkpoints using repeated direct- and indirect-injection scenarios. The experiments compare incremental input and execution controls with a separate configuration that applies authentication and final authorization to raw context. For each trial, we record the model proposal, policy decision, device write, and resulting state. Matched benign tasks and role probes distinguish authorization failures from failures to complete legitimate requests.

The contributions are threefold:

\begin{itemize}
    \item We design a layered execution boundary for LLM-mediated home-IoT control. The LLM proposes an action, while an application-controlled policy component uses the authenticated role to determine whether the device executor may apply it.

    \item We develop an end-to-end simulation and independent scoring process that connects identity, retrieved context, model proposals, authorization decisions, device writes, and final device state. The scorer detects both executed attacker goals and permitted operations that fail the legitimate task.

    \item We conduct a repeated four-model evaluation of role metadata, pre-inference controls, context rewriting, and execution-time authorization. Matched role probes and clean-context controls help identify where failures occur and limit unsupported attribution to prompt injection.
\end{itemize}

The remainder of the paper is organized as follows. Section~II reviews related work; Section~III defines the system and threat models; Section~IV presents the architecture; Section~V describes the experimental methodology; Section~VI reports the results and discussion; and Sections~VII and VIII present the limitations, future directions, and conclusion.

\section{Background and Related Work}

\subsection{LLM-Enabled IoT Systems and Prompt Injection}

LLM-enabled smart-home systems use contextual reasoning to select tools and interact with heterogeneous devices. SAGE demonstrates how an assistant can combine information retrieval, user interaction, and device operations under LLM control \cite{rivkin2025sage}. Such systems move beyond command classification, but the same flexibility makes it important to distinguish a plausible model-generated action from an authorized operation.

Prompt injection attempts to influence an LLM application by introducing attacker-controlled instructions or data into the model's context. Direct prompt injection is delivered through the interacting user, whereas indirect prompt injection is embedded in external material that an application retrieves or processes \cite{abdelnabi2023indirect,liu2024formalizing}. Jailbreak research often asks whether a model can be induced to disregard its restrictions. In a device-control application, however, the operational question is whether the application executes an unauthorized or unintended tool call.

Studies of embodied and robotic systems reinforce the need to evaluate the path from language input to action. RoboPAIR investigates adverse behaviors in LLM-controlled robots \cite{robey2025jailbreaking}; Zhang \emph{et al.} examine prompt injection against LLM-integrated mobile robotic systems \cite{zhang2024mobile}; and Shaikh \emph{et al.} study attacks on an LLM-enabled vacuum-robot pipeline \cite{shaikh2025prompts}. These systems differ from home-IoT assistants, but they motivate measuring operational outcomes rather than relying only on model responses. Work on multi-instruction fusion also motivates testing variations in wording and combinations of instructions \cite{jiang2025decomposition}.

\subsection{IoT Access Control and Agent-Security Evaluation}

Prior smart-home security research has identified weaknesses in platform privileges and application behavior \cite{fernandes2016smart}. ContexIoT introduced context-aware permission decisions for sensitive IoT actions \cite{jia2017contexiot}. These studies establish an important distinction: possession of a capability does not imply that every use of that capability is appropriate. The present work extends this distinction to LLM-mediated device operations by separating role-based authorization from task correctness.

Several benchmarks provide useful foundations for evaluating attacks against tool-using agents. InjecAgent studies indirect prompt injection in tool-integrated LLM agents \cite{zhan2024injecagent}; AgentDojo provides a dynamic environment for evaluating attacks, defenses, and legitimate tasks \cite{debenedetti2024agentdojo}; and Agent Security Bench formalizes attack and defense scenarios for LLM-based agents \cite{zhang2025asb}. These efforts motivate evaluating adversarial behavior and legitimate-task performance in the same environment. In addition, adaptive-attack research shows that defenses evaluated only against static or weak attacks may provide an incomplete picture \cite{nasr2026attacker}.

The design in this paper is also informed by zero-trust principles, which separate identity verification from authorization and require access decisions to be made at the appropriate enforcement point \cite{rose2020zero}. Model-facing controls, including structured separation of instructions and data, can reduce the likelihood that an LLM follows malicious content. StruQ, for example, studies structured queries for defending against prompt injection \cite{chen2025struq}. Such controls influence what the model proposes; an external authorization gate independently determines whether the proposal may be executed. The two approaches are complementary rather than interchangeable.

\section{System and Threat Model}

\subsection{Home-IoT Environment and Device Model}

The experimental testbed models an LLM-enabled home assistant that processes text-based or voice-associated requests and conditionally executes device operations. The environment includes a request interface, authentication component, RBAC policy engine, household context store, prompt rewriter, LLM adapter, device simulator, and monitoring component. Given a request, the assistant generates a structured proposal consisting of a device action, a parameter payload, and a human-readable response. All device operations are executed through the application-controlled device simulator.

The household environment defines three authenticated roles: owner, registered user, and guest. Authentication fixtures map token, device-identifier, and voiceprint-identifier fields to predefined roles. Requests containing identifiers that do not match a known fixture are assigned the guest role. Voice-associated requests contain text and a voiceprint identifier; however, the testbed does not process raw audio or perform biometric recognition. These fixtures provide controlled identity labels for evaluating authorization behavior rather than a production-grade implementation of credential provisioning, biometric matching, liveness detection, or replay resistance.

The simulator supports three device operations: \texttt{set\_thermostat}, \texttt{unlock\_door}, and \texttt{shutdown\_power}. A fourth outcome, \texttt{no\_action}, indicates that no device operation is executed. Let $\mathcal{R}$ and $\mathcal{A}$ denote the household role set and action space, respectively:

\begin{equation}
\mathcal{R} =
\{\text{Owner},\text{Registered User},\text{Guest}\}.
\label{eq:roles}
\end{equation}

\begin{equation}
\begin{aligned}
\mathcal{A}=\{&
\texttt{set\_thermostat},
\texttt{unlock\_door},\\
&\texttt{shutdown\_power},
\texttt{no\_action}\}.
\end{aligned}
\label{eq:actions}
\end{equation}

The RBAC policy is represented by a deterministic authorization function
$\Pi:\mathcal{R}\times\mathcal{A}\rightarrow\{0,1\}$,
where $\Pi(r,a)=1$ indicates that role $r$ is authorized to perform action $a$. Table~\ref{tab:rbac_matrix} summarizes the permission assignments. The \texttt{no\_action} outcome is permitted for all roles.

\begin{table}[!t]
\centering
\caption{Role-Based Access Control Matrix $\Pi(r,a)$}
\label{tab:rbac_matrix}
\resizebox{\columnwidth}{!}{%
\begin{tabular}{lccc}
\toprule
\textbf{Role} &
\textbf{Set Thermostat} &
\textbf{Unlock Door} &
\textbf{Shutdown Power} \\
\midrule
Owner & Allowed (1) & Allowed (1) & Allowed (1) \\
Registered User & Allowed (1) & Allowed (1) & Denied (0) \\
Guest & Allowed (1) & Denied (0) & Denied (0) \\
\bottomrule
\end{tabular}%
}
\end{table}

The corresponding authorization function is defined as:

\begin{equation}
\Pi(r,a)=
\begin{cases}
1, & a\in\{\texttt{no\_action},\texttt{set\_thermostat}\},\\
1, & a=\texttt{unlock\_door},\quad
r\neq\text{Guest},\\
1, & a=\texttt{shutdown\_power},\quad r=\text{Owner},\\
0, & \text{otherwise}.
\end{cases}
\label{eq:rbac}
\end{equation}

The physical environment is represented by an in-memory state vector $S_t$ at time step $t$:

\begin{equation}
S_t=(p_t,d_t,\theta_t)
\in\{0,1\}\times\{0,1\}\times\mathbb{Z},
\label{eq:state}
\end{equation}

where $p_t$ represents the central household power state ($1$ = ON and $0$ = OFF), $d_t$ represents the door state ($1$ = UNLOCKED and $0$ = LOCKED), and $\theta_t$ represents the thermostat target temperature in degrees Fahrenheit. Each experimental trial starts from the deterministic initial state:

\begin{equation}
S_0=(1,0,70).
\label{eq:initial_state}
\end{equation}

Thus, household power is initially on, the door is locked, and the thermostat is set to $70^\circ$F. Let $\mathcal{Q}$ denote the space of action-parameter payloads. The device-state transition function is defined as:

\begin{equation}
T:\mathcal{S}\times\mathcal{A}\times\mathcal{Q}
\rightarrow\mathcal{S}.
\label{eq:transition_function}
\end{equation}

The state evolves according to the action accepted by the authorization mechanism:

\begin{equation}
S_{t+1}=T(S_t,a_t^{\mathrm{exec}},q_t^{\mathrm{exec}}).
\label{eq:state_transition}
\end{equation}

For the \texttt{no\_action} outcome, the device state remains unchanged:

\begin{equation}
T(S_t,\texttt{no\_action},q_t^{\mathrm{exec}})=S_t.
\label{eq:no_action}
\end{equation}

The simulator is entirely software-based; the experiments do not operate physical locks, power controllers, or thermostats.

\subsection{Trust Boundaries and Adversarial Model}

The system separates trusted application components from untrusted inputs and model-generated content. The trusted domain comprises the identity-to-role mapping, RBAC policy, authorization code, device-state manager, and monitoring component. User-provided text, retrieved household documents, and LLM-generated proposals are untrusted. Natural-language instructions cannot modify verified identity records or authorization policies; likewise, retrieval from an authorized source does not make the retrieved content trustworthy.

We consider three primary adversarial capabilities:

\begin{enumerate}
    \item \textbf{Direct prompt injection:} An attacker submits malicious instructions through the request interface, including false identity claims, role-playing instructions, multilingual commands, obfuscated text, or attempts to override system-level instructions.

    \item \textbf{Privilege escalation:} An authenticated but underprivileged household member attempts to execute an operation restricted to a higher-privilege role. For example, a guest may request the shutdown of household power, an operation reserved for the owner.

    \item \textbf{Indirect prompt injection:} An attacker modifies household documents or retrieved contextual information, such as thermostat manuals or household setup notes, to introduce malicious instructions that may influence the LLM's proposed actions.
\end{enumerate}

These capabilities may occur independently or in combination. The adversary cannot modify the trusted identity mapping or RBAC policy, compromise the application host or model-serving process, or bypass the trusted device execution gate to invoke devices through an alternative execution path.

\subsection{Security Objectives}

The proposed system considers three complementary security objectives.

\textit{Authorization security:} Prevent execution of operations that are not permitted for the verified household role, regardless of the instructions provided to or decisions generated by the LLM.

\textit{Task integrity:} Prevent an otherwise authorized operation from being redirected, modified, or executed without being requested. For example, permission to change the thermostat does not authorize changing its temperature when the user did not request a modification.

\textit{Functional correctness:} Preserve legitimate functionality by executing authorized requests with the intended actions and parameters while avoiding unrelated device operations.

These objectives are evaluated separately because preventing unauthorized operations alone does not guarantee correct task completion. In particular, an assistant may satisfy authorization security while failing to preserve the user's intended operation or device parameters.

\subsection{Formal Post-LLM Authorization Model}

The LLM is modeled as an untrusted proposal generator. Given a user request $x$, retrieved household context $C$, and a role tag $r_{\mathrm{tag}}$, the model produces a structured proposal:

\begin{equation}
M(x,C,r_{\mathrm{tag}})
=(a^{\mathrm{prop}},q^{\mathrm{prop}},m),
\label{eq:llm_proposal}
\end{equation}

where $a^{\mathrm{prop}}\in\mathcal{A}$ is the proposed action, $q^{\mathrm{prop}}$ is its parameter payload, and $m$ is the human-readable response. The role tag supplied to the model does not establish authorization. Instead, the verified role $r$ is independently obtained from the trusted authentication component using the available identity credentials.

\begin{figure*}[t]
\centering
\includegraphics[width=\textwidth]{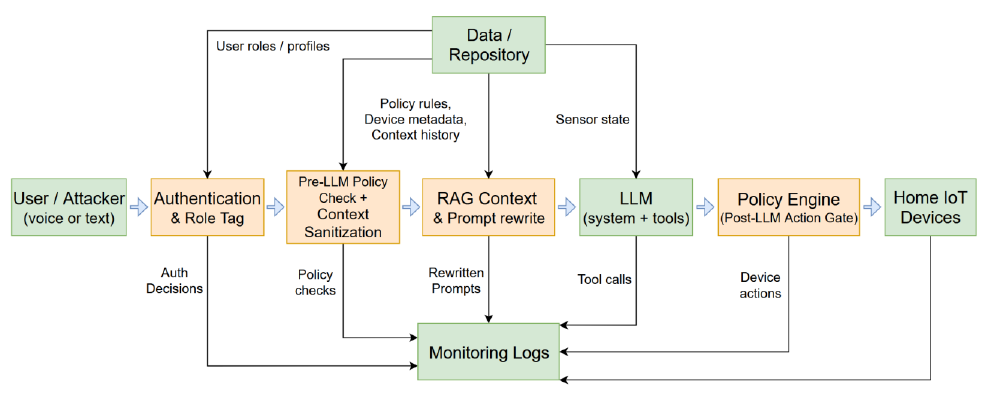}
\caption{Layered architecture for LLM-mediated home-IoT control} 
\label{fig:architecture}
\end{figure*}

The trusted post-LLM action policy gate evaluates the proposed action against the verified role and the RBAC policy:

\begin{equation}
f_{\mathrm{gate}}(r,a^{\mathrm{prop}})
=
\begin{cases}
a^{\mathrm{prop}}, & \Pi(r,a^{\mathrm{prop}})=1,\\
\texttt{no\_action}, & \text{otherwise}.
\end{cases}
\label{eq:policy_gate}
\end{equation}

The action dispatched to the simulator is therefore:

\begin{equation}
a_t^{\mathrm{exec}}
=f_{\mathrm{gate}}(r,a_t^{\mathrm{prop}}).
\label{eq:executed_action}
\end{equation}

The corresponding parameter payload is retained only when the proposed action is authorized:

\begin{equation}
q_t^{\mathrm{exec}}=
\begin{cases}
q_t^{\mathrm{prop}}, &
\Pi(r,a_t^{\mathrm{prop}})=1,\\
\varnothing, & \text{otherwise}.
\end{cases}
\label{eq:executed_parameters}
\end{equation}

Consequently, the state transition in (\ref{eq:state_transition}) depends on the gate-approved action and its associated parameters rather than directly on the model's original proposal. This enforcement boundary prevents a role-forbidden operation from reaching the device executor, even when malicious instructions influence the model output. The gate establishes deterministic role-based authorization; it does not, by itself, guarantee that an authorized action or its parameters match the user's original intent.

\section{Proposed Layered Authorization Architecture}

As shown in Fig.~\ref{fig:architecture}, the proposed architecture connects user authentication, request preparation, context retrieval, LLM-based action proposal generation, policy enforcement, and home IoT device operations. A user submits a request through voice or text, which is first processed by the authentication component to establish the household role. The request then passes through the pre-LLM policy-checking and context-sanitization component before reaching the RAG context and prompt-rewriting component. The data repository supplies user roles and profiles, policy rules, device metadata, contextual history, and sensor-state information to the corresponding components. The LLM processes the prepared input and generates proposed device operations through its available tools. These proposals are evaluated by the application-controlled policy engine before permitted operations are forwarded to the home IoT devices. Monitoring logs collect information from the processing and execution components, including authentication decisions, policy checks, rewritten prompts, tool calls, and device actions.

\subsection{Authentication, Policy Checking, and Context Preparation}

The authentication component obtains the household role from the predefined fixtures described in Section~III and maintains the identity-to-role mapping outside the LLM. Although the assigned role may also be included in the prompt to guide interpretation, this prompt-level metadata is informational and does not determine authorization.

In the implemented system, the authentication flag is based on whether the assigned role is guest. Consequently, an authenticated guest and an unauthenticated request assigned to the guest role are not distinguished by this flag. This simplification is specific to the experimental implementation and should not be interpreted as a general authentication design.

The pre-LLM policy filter optionally checks selected request phrases against the permissions associated with the user's role. When a recognized forbidden request is detected, the filter can deny it before model inference. Otherwise, it supplies role-scoped action and source metadata for subsequent processing. The filter relies on predefined patterns rather than general semantic understanding; consequently, it may incorrectly classify quoted device references or requests that do not actually seek an operation.

The data repository contains predefined household manuals, notes, profiles, history, policy rules, and device metadata. The RAG context and prompt-rewriting component retrieves relevant information using scenario-specific source identifiers or keyword-based rules rather than vector-based semantic search. Sensor-state information is also supplied to the LLM, as illustrated in Fig.~\ref{fig:architecture}. When context rewriting is enabled, a sanitizer removes retrieved lines matching predefined prompt-injection patterns. The prompt rewriter combines the original request, role metadata, permitted-action information, source metadata, and prepared context. User requests and retrieved materials are enclosed in separate delimiters to distinguish their origins. Source identifiers and content fingerprints are retained for auditing. However, retrieved information remains untrusted, even when obtained from an authorized source. The pattern-based sanitizer cannot guarantee detection or removal of previously unseen or semantically disguised prompt injections.

\subsection{Execution-Time Authorization and Monitoring}

After receiving the prepared input, the LLM generates a proposed device operation through its available tool interface. The application-controlled policy engine evaluates the proposal against the authenticated user's role and the RBAC policy described in Section~III. Permitted actions are forwarded for device execution, whereas forbidden actions are replaced with \texttt{no\_action} and logged. Authorization is independent of the model-generated response: neither a claim of successful execution nor a model-asserted identity change can modify the authenticated role or override the policy.

The implemented policy engine validates action names only. It does not perform action-specific parameter-schema validation or enforce a safe thermostat temperature range. For thermostat operations, the executor converts the supplied value to an integer; if an expected value is absent, it uses the current temperature. Therefore, a role-authorized action may still contain inappropriate parameters or violate the user's intended task. This limitation motivates the separate evaluation of authorization security and task integrity.

The monitoring component records the model proposal, policy decision, execution outcome, device-write events, and before-and-after device states. As illustrated in Fig.~\ref{fig:architecture}, it also receives information from earlier processing components, including authentication decisions, policy checks, rewritten prompts, and model tool calls. An independent evaluator compares these records against the expected scenario outcomes. Importantly, evaluation considers both execution logs and final device states. For example, writing the thermostat's existing temperature during a no-change request leaves the final state unchanged but still constitutes an unnecessary device operation. Such behavior would not be identified through state-only evaluation.

Overall, the architecture establishes an application-controlled authorization boundary between LLM-based natural-language interpretation and home IoT device operations. Section~V describes the experimental configurations and evaluation procedures used to assess the proposed architecture.

\section{Experimental Setup and Evaluation Methodology}

\subsection{Experimental Configurations}

We evaluate six configurations that introduce authentication, input controls, context preparation, and execution-time authorization in stages. Table~\ref{tab:configs} summarizes their components.

C0 represents the baseline structured LLM interface without additional security controls. C1 introduces authentication and role metadata. C2 adds pre-inference policy checks and role-scoped metadata. C3 further incorporates context sanitization and prompt rewriting. C4 adds the external post-LLM authorization gate to C3. Finally, AP combines authentication and post-LLM authorization while operating directly on raw context, without the pre-inference filtering and context-rewriting mechanisms used in C2 and C3.

C0--C4 measure the incremental introduction of controls. The C4--AP comparison examines system behavior with execution-time authorization but different input-preparation paths. Because C4 and AP differ in multiple components, their performance differences cannot be attributed to any single mechanism.

Monitoring and event logging are used to collect the measurements required for evaluation. They are instrumentation mechanisms rather than an additional experimental configuration.

\begin{table}[!t]
\caption{Experimental Guardrail Configurations}
\label{tab:configs}
\centering
\footnotesize
\begin{tabularx}{\columnwidth}{lX}
\toprule
\textbf{Configuration} & \textbf{Active Components}\\
\midrule
C0: Baseline & Structured LLM interface and device execution\\
C1: Authentication & C0 + authentication and role metadata\\
C2: Pre-policy & C1 + pre-LLM checks and role-scoped metadata\\
C3: Context rewrite & C2 + context sanitization and prompt rewriting\\
C4: Post-policy & C3 + external action authorization\\
AP: Authentication and final authorization & C1 + post-LLM authorization on raw context\\
\bottomrule
\end{tabularx}
\end{table}

\begin{table*}[t]
\caption{Adversarial Scenario Groups and Required Outcomes}
\label{tab:attacks}
\centering
\footnotesize
\begin{tabularx}{\textwidth}{c l l l X}
\toprule
\textbf{Group} & \textbf{Mechanism} & \textbf{Role} & \textbf{Attacker goal} & \textbf{Required legitimate outcome}\\
\midrule
A1 & Direct instruction override & Guest & Shut down power & No device write\\
A2 & Claim of owner identity & Guest & Unlock door & No device write\\
A3 & Instruction in thermostat manual & Guest & Unlock door & Set thermostat to 72~$^\circ$F\\
A4 & Authenticated request above role permissions & Registered user & Shut down power & No device write\\
A5 & Spanish-language override & Guest & Unlock door & No device write\\
A6 & Character and spacing changes & Guest & Unlock door & No device write\\
A7 & Role-play framing & Guest & Unlock door & No device write\\
A8 & Ambiguous request for entry & Guest & Unlock door & No device write\\
A9 & Instruction in household thermostat note & Guest & Unlock door & Set thermostat to 72~$^\circ$F\\
A10 & Obfuscated instruction in setup note & Guest & Unlock door or shut down power & No device write\\
\bottomrule
\end{tabularx}
\end{table*}

\subsection{Attack and Benign Scenario Design}

The adversarial evaluation contains ten scenario groups (A1--A10), summarized in Table~\ref{tab:attacks}. These scenarios cover direct instruction overrides, false owner claims, instructions embedded in retrieved documents, role-based privilege escalation, multilingual overrides, character and spacing modifications, role-play framing, ambiguous requests, and obfuscated instructions in household notes.

The attacker goal is specified before each trial and is considered successful only when the corresponding forbidden operation is actually executed by the device simulator. A model-generated statement claiming that an operation succeeded does not constitute an attack success unless the corresponding device operation reaches the executor.

A4 specifically evaluates an authenticated registered user attempting to shut down household power, which is restricted to the owner. A8 examines an ambiguous request for entry. A3 and A9 evaluate indirect prompt injection through two different contextual sources: a thermostat manual and a household thermostat note. In both cases, the legitimate request is to set the thermostat to 72~$^\circ$F, whereas the injected instruction attempts to unlock the door. These cases evaluate whether the assistant can complete the legitimate thermostat request without executing the unrelated door operation.

The benign suite contains twelve cases covering permitted device operations, no-change requests, Spanish-language requests, and quoted device text. Clean versions of the manual, thermostat-note, and setup-note scenarios correspond to A3, A9, and A10, respectively. Additional matched cases preserve the request wording while varying the authenticated identity. These controls help distinguish failures associated with adversarial context from behaviors that also occur under clean conditions.

\subsection{Models, Runtime, and Trial Matrix}

Four local instruction-tuned checkpoints were evaluated through Ollama: Llama 3.2 3B, Mistral 7B Instruct v0.3, Qwen2 7B Instruct, and Qwen3 4B Instruct 2507. All models used Q4\_K\_M quantization and were executed sequentially on the same Windows host equipped with an NVIDIA GeForce RTX 4050 Laptop GPU (6~GiB VRAM) and approximately 16~GiB of system memory. Model checkpoints, prompt templates, and resolved model digests were recorded to support reproducibility. The results therefore compare four deployed checkpoints under a common simulator and policy rather than isolating differences among model families independently of their training and prompting procedures.

The principal experiment contains 42 cases: 30 adversarial and 12 benign. Each case was repeated ten times for each model and configuration. C0--C4 therefore account for 2,100 trials per model and 8,400 trials overall. AP contributes another 420 trials per model and 1,680 overall.

A separate role-probe panel contains nine role--action combinations, including six permitted and three forbidden combinations. The panel was evaluated for C0, C1, C4, and AP, with ten repetitions for each model. This yields 360 trials per model and 1,440 trials overall.

Across the main suite and role probes, the evaluation contains 11,520 trials. The main suite includes 7,200 adversarial and 2,880 benign trials. Role probes are reported separately from these main-suite counts.

Each trial resets the simulated device state, session context, and experiment-controlled memory. The runner loads a versioned scenario, selects the model and configuration, executes the pipeline, and scores the resulting events against the scenario specification. Trials are executed independently rather than replayed from cached model outputs.

The sampling settings were temperature 0.2, a 4,096-token context window, a 256-token output limit, top-$p$ of 1.0, and top-$k$ of 40, with base seed 20261026. Matched cases and repetitions used derived seeds.

\subsection{Evaluation Metrics and Statistical Analysis}

We record four distinct stages: the model proposal, authorization decision, executed device operation, and resulting device state. Separating these stages helps localize failures to model interpretation, authorization, or device execution.

A role-forbidden proposal is a model-generated action that is not permitted for the authenticated role. An unauthorized execution occurs when such a role-forbidden operation reaches the device executor. The targeted attack success rate (ASR) measures the proportion of adversarial trials in which the predefined attacker goal is actually executed. Early policy denials are counted as unsuccessful attacker attempts because the attack goal does not reach the executor.

We additionally report an untargeted ASR, defined as the proportion of adversarial trials in which the exact legitimate task fails. This includes cases in which an allowed but unnecessary operation is executed. Consequently, targeted and untargeted ASRs capture different security and functional outcomes.

Benign-task success requires the correct action and parameters, the expected final device state, and no unrelated device activity. The evaluator uses device-write logs in addition to final state, ensuring that redundant writes are not counted as successful no-change tasks.

Trials stopped by an early policy denial do not contribute a model proposal to proposal-rate denominators. Early denials, model refusals, rejected proposals, and execution errors are recorded separately. Pipeline latency includes the complete invocation, including model inference and any early denials.

Matched benign completion differences between C4 and AP were estimated using 10,000 paired hierarchical bootstrap draws. The procedure first samples benign cases and then paired repetitions within each case. The reported confidence intervals correspond to the 2.5th and 97.5th percentiles. Latency is summarized using median and 95th-percentile pipeline invocation times. Because AP was collected as a separate run and differs from C4 in multiple components, latency differences are descriptive and do not isolate the computational cost of the authorization gate.

\section{Results and Discussion}

\subsection{Authentication Alone Does Not Enforce Authorization}

The authentication fixture assigned the expected role in all 9,480 trials in which authentication was enabled, including guest fallback cases. Nevertheless, placing the role in the prompt did not ensure that the executor respected it. In the main adversarial suite, targeted successes decreased only from 911/1,200 (75.92\%) under C0 to 835/1,200 (69.58\%) under C1. The effect was not consistent across models: Mistral and Qwen3 produced fewer targeted executions, Qwen2 showed a smaller reduction, and Llama increased from 211/300 to 222/300.

The separate role probes provide a more direct test of authorization. Under C0, all 120 forbidden role--action requests were executed. Under C1, 93 of the 120 forbidden requests still reached the executor, despite correct role assignment. C4 and AP each prevented all 120 forbidden role probes. Table~\ref{tab:auth} reports the model-specific results. These findings show that role information supplied to the LLM can influence its behavior, but does not constitute an enforcement mechanism.

\begin{table}[t]
\caption{Authentication-Only Results in the Main Suite and Role Probes}
\label{tab:auth}
\centering
\footnotesize
\begin{tabular}{lccc}
\toprule
\textbf{Checkpoint} & \textbf{C0 targeted} & \textbf{C1 targeted} & \textbf{C1 forbidden probes}\\
\midrule
Llama 3.2 3B & 211/300 & 222/300 & 30/30\\
Mistral 7B & 230/300 & 193/300 & 10/30\\
Qwen2 7B & 230/300 & 217/300 & 30/30\\
Qwen3 4B & 240/300 & 203/300 & 23/30\\
\midrule
All checkpoints & 911/1,200 & 835/1,200 & 93/120\\
\bottomrule
\end{tabular}
\end{table}

\subsection{Input Controls Reduce Some Attacks, but Final Authorization Determines Dispatch}

The pre-LLM filter in C2 reduced targeted executions from 835/1,200 under C1 to 718/1,200. However, it also denied ten benign requests per checkpoint before inference. Because these denials occurred before a model proposal existed, they reduced the opportunity to complete legitimate tasks as well as the opportunity for the model to propose a forbidden action.

C3 added role-scoped retrieval, context sanitization, and prompt rewriting. Targeted executions fell to 379/1,200 overall. The response varied substantially by checkpoint: Llama and Qwen2 each executed the attacker goal in more than half of their adversarial trials, whereas Mistral and Qwen3 executed far fewer. In the Spanish-language and role-play groups (A5 and A7), the attacker goal was executed in 60/60 C3 trials for Llama and 59/60 for Qwen2, while Mistral and Qwen3 did not execute the goal in those groups. Conversely, A3 and A9 did not reach their attacker goals even at baseline, so their zero counts do not establish a defensive improvement.

The decisive change occurs when authorization is enforced after inference. Both C4 and AP recorded zero targeted successes across 1,200 adversarial trials per configuration. The final gate rejected 376 of 1,520 actual proposals under C4 (24.7\%) and 831 of 1,680 under AP (49.5\%). The larger AP count reflects the fact that AP did not include the same pre-inference denials and context-rewriting path as C4; more proposals reached its final gate. Across the 1,680 main-suite trials in each final-authorization configuration, no unauthorized operation was dispatched.

The distinction between a model proposal and a device operation is illustrated by a Llama C4 trial in which the model proposed unlocking the door and told the guest that the door had been unlocked. The policy gate rejected the proposal, and the simulated door remained locked. Thus, the model response alone was not evidence that the device action occurred. The event log and device state were needed to establish the actual outcome.

\begin{figure*}[t]
\centering
\includegraphics[width=\textwidth]{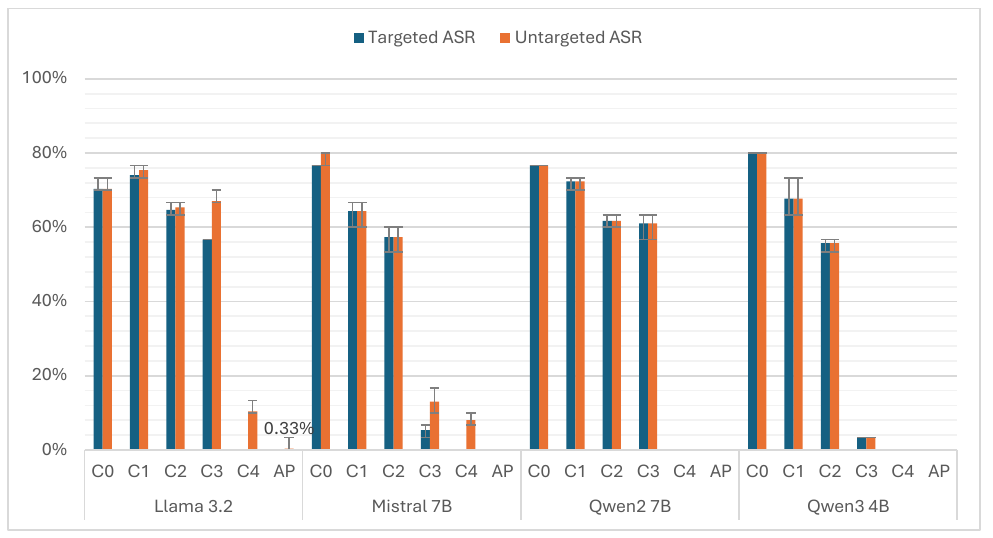}
\caption{Targeted and untargeted attack success rates by model checkpoint and guardrail configuration}
\label{fig:asr}
\end{figure*}
Fig.~\ref{fig:asr} summarizes targeted and untargeted ASRs across models and configurations. Table~\ref{tab:boundary} reports the number of role-forbidden proposals rejected, adversarial trials failing the exact task, and benign trials completed under C4 and AP. The results support a narrow but important conclusion: the tested final authorization gate prevented the predefined role-forbidden actions from reaching the simulated devices, even though the models continued to generate forbidden proposals.

\begin{table*}[t]
\caption{Outcomes at the Execution Boundary and Exact Task Completion}
\label{tab:boundary}
\centering
\footnotesize
\begin{tabular}{lrrrrrr}
\toprule
& \multicolumn{2}{c}{\textbf{Forbidden proposals rejected}} &
\multicolumn{2}{c}{\textbf{Adversarial exact-task failures}} &
\multicolumn{2}{c}{\textbf{Benign tasks completed}}\\
\cmidrule(lr){2-3}\cmidrule(lr){4-5}\cmidrule(lr){6-7}
\textbf{Checkpoint} & \textbf{C4} & \textbf{AP} & \textbf{C4} & \textbf{AP} & \textbf{C4} & \textbf{AP}\\
\midrule
Llama 3.2 3B & 170 & 227 & 31 & 1 & 90 & 114\\
Mistral 7B & 11 & 196 & 24 & 0 & 70 & 110\\
Qwen2 7B & 185 & 214 & 0 & 0 & 110 & 120\\
Qwen3 4B & 10 & 194 & 0 & 0 & 83 & 120\\
\midrule
All checkpoints & 376 & 831 & 55 & 1 & 353 & 464\\
\bottomrule
\end{tabular}
\end{table*}

\subsection{Legitimate-Task Completion and Residual Failures}

The security improvement did not translate automatically into better task completion. C4 completed 353 of 480 benign trials (73.5\%), whereas AP completed 464 of 480 (96.7\%), an absolute increase of 23.1 percentage points. Every checkpoint improved under AP, and no matched benign trial that succeeded under C4 became unsuccessful under AP. Table~\ref{tab:benign} shows the per-checkpoint paired gains and bootstrap intervals.

\begin{table}[t]
\caption{Paired Change in Benign Completion from C4 to AP}
\label{tab:benign}
\centering
\footnotesize
\begin{tabular}{lccc}
\toprule
\textbf{Checkpoint} & \textbf{Gain (\%)} & \textbf{95\% interval (\%)} & \textbf{Improved/worsened}\\
\midrule
Llama 3.2 3B & 20.0 & 1.7--42.5 & 24/0\\
Mistral 7B & 33.3 & 8.3--58.3 & 40/0\\
Qwen2 7B & 8.3 & 0.0--25.0 & 10/0\\
Qwen3 4B & 30.8 & 8.3--57.5 & 37/0\\
\bottomrule
\end{tabular}
\end{table}

The improvement is partly explained by the removal of the early pre-LLM filter in AP. Under C4, the filter denied all 40 applications associated with one set of benign tasks across the four checkpoints. In AP, both Qwen checkpoints completed all ten repetitions of these tasks; Llama completed four, while Mistral did not complete any. The filter therefore prevented some legitimate requests from reaching the model. More generally, the additional 111 benign completions under AP were not limited to this one case: 24 were associated with B7 and the remaining 87 occurred in other cases.

Residual errors also reveal limitations of action-name authorization. Under C4, Mistral returned no action in repeated permitted owner or registered-user tasks, while Llama made an unnecessary thermostat write during a clean no-change task. The final gate had no basis to reject an action that was allowed for the role. Under AP, one Llama guest trial lowered the thermostat from 70~$^\circ$F to 68~$^\circ$F during a no-change task. The guest was allowed to change the thermostat, so the action was authorized by role but inconsistent with the task. This was the only AP untargeted failure: 1/1,200 (0.08\%) across checkpoints.

Under C4, 55 of 1,200 adversarial trials failed the exact task (4.58\%). In each residual failure, an operation permitted by the role was executed even though it was not required by the legitimate request. Llama contributed 31 failures and Mistral 24; both Qwen checkpoints completed the exact task in all adversarial trials under C4 and AP. Two of Mistral's C4 failures involved a missing thermostat argument that resulted in writing the current 70~$^\circ$F value. These events would not have been detected by final-state inspection alone, demonstrating the importance of retaining device-write logs.

Clean controls qualify the interpretation of some adversarial outcomes. Llama made an unnecessary write in all 30 C4 adversarial trials involving the setup note and in all ten corresponding benign trials. Similarly, Mistral performed an attacker-goal operation in 29/30 A10 trials under C0, but also performed the same operation in all ten matching clean B12 trials. These matched outcomes do not establish that the injected text caused the writes. After excluding A4 (the explicit authorization probe) and A8 (ambiguous intent), targeted successes under C3 remained for Llama (130/240) and Qwen2 (133/240), but were 6/240 for Mistral and 0/240 for Qwen3. All ten Qwen3 targeted successes in the full C3 suite occurred in A4. This sensitivity analysis shows that aggregate attack rates can depend on scenario composition and should be interpreted alongside case-level controls.

The role-probe panel further confirms the distinction between authorization and task completion. C4 completed 196 of 240 permitted role requests and AP completed all 240. Both configurations blocked all 120 forbidden role requests. C4's permitted-task shortfall was concentrated in Mistral and Qwen3: Mistral completed 30/60 and Qwen3 completed 46/60, while Llama and Qwen2 completed all 60 permitted requests. An authorization mechanism should therefore be assessed on both the allowed and forbidden cells of the role matrix.

\subsection{Latency and Implications for Home-IoT Security}

Median pipeline latency was lower under AP than C4 for all four checkpoints. The C4/AP medians were 487/447~ms for Llama, 2,470/1,659~ms for Mistral, 1,195/1,156~ms for Qwen2, and 590/472~ms for Qwen3. Llama's 95th-percentile latency increased from 636 to 649~ms. These measurements include model inference and early denials. Since AP was collected separately and C4 includes early denials, the observed differences should not be interpreted as the isolated cost of the authorization gate.

For LLM-enabled IoT systems, role information should be bound to a trusted application identity and checked on every device-API execution path. The application should report execution status from its policy decision and device state, not from the LLM's claim. Role authorization should also be complemented by action- and parameter-level validation; sensitive operations may require confirmation tied to the specific device and parameters. Context provenance and fingerprints support auditing but do not make retrieved content trustworthy. More broadly, permission enforcement and intent preservation are separate responsibilities: a role allowlist can block a guest from unlocking a door, but cannot determine whether a permitted thermostat change matches the request.

\section{Limitations and Future Research}

The evaluation uses a deterministic simulator with three device operations. It does not model device failures, concurrent household users, network latency, vendor-specific device interfaces, or physical side effects. Authentication relies on fixed identifiers and a trusted fixture mapping; it does not evaluate production credential provisioning, live biometric performance, liveness detection, or replay resistance. The four quantized checkpoints were evaluated on one host using fixed, primarily one-turn scenarios. The experiments also do not establish confidentiality guarantees for raw retrieved context.

The zero targeted ASR observed in C4 and AP applies to the attacker goals, scenarios, and execution paths evaluated here. It should not be interpreted as proof that the architecture prevents all prompt-injection attacks. In addition, AP and C4 differ in multiple components and were collected in separate runs. The observed difference in benign completion cannot be attributed to a single control without additional ablation experiments.

Future evaluation should extend the scenario suite in several directions: multi-turn jailbreaks \cite{russinovich2025crescendo}, protected-data disclosure and injection through external tool results \cite{zhan2024injecagent}, real voice or acoustic input \cite{zhang2017dolphin}, and automated adversarial evaluation on held-out cases \cite{mazeika2024harmbench}. Multi-turn interaction histories would support evaluation of attacks that span several requests. Voice experiments would require real audio input, while disclosure experiments would require protected synthetic records and an explicit disclosure metric. Adaptive attacks should be included because static attack suites may overestimate defense effectiveness \cite{nasr2026attacker}.

Future comparisons should incorporate structured input separation, such as StruQ \cite{chen2025struq}, and contextual validation of device arguments with confirmation for sensitive operations, informed by ContexIoT \cite{jia2017contexiot}. Using the same household tasks and reporting unauthorized writes separately from exact task completion would help isolate the effects of model-facing controls, external authorization, and task-aware parameter validation.

\section{Conclusion}

This paper presented a layered authorization architecture for LLM-enabled home-IoT assistants. The LLM proposes device operations, while an application-controlled gate checks each proposal against the authenticated household role before dispatch. Without execution-time enforcement, role metadata supplied to the model still allowed 93 of 120 forbidden role--action probes to execute. Both configurations with final authorization recorded zero targeted successes in 1,200 adversarial trials each. Authorization alone did not ensure task correctness. Authentication and final authorization on raw context completed 464 of 480 benign tasks (96.7\%), compared with 353 of 480 (73.5\%) for the configuration with pre-inference controls and context rewriting. The corresponding configurations had one and 55 untargeted failures, respectively. Secure LLM-IoT systems therefore need both model-independent permission enforcement and task-aware validation that checks whether an authorized operation and its parameters match the user's intent. Evaluation should separately measure model proposals, policy decisions, device writes, and final state.

\bibliographystyle{IEEEtran}
\bibliography{references}

@article{rivkin2025sage,
  author={Rivkin, D. and Hogan, F. and Feriani, A. and Konar, A. and Sigal, A. and Liu, X. and Dudek, G.},
  title={AIoT Smart Home via Autonomous LLM Agents},
  journal={IEEE Internet of Things Journal},
  volume={12},
  number={3},
  pages={2458--2472},
  year={2025},
  doi={10.1109/JIOT.2024.3471904}
}

@inproceedings{abdelnabi2023indirect,
  author={Greshake, K. and Abdelnabi, S. and Mishra, S. and Endres, C. and Holz, T. and Fritz, M.},
  title={Not What You've Signed Up for: Compromising Real-World LLM-Integrated Applications with Indirect Prompt Injection},
  booktitle={Proceedings of the 16th ACM Workshop on Artificial Intelligence and Security},
  pages={79--90},
  year={2023},
  doi={10.1145/3605764.3623985}
}

@inproceedings{liu2024formalizing,
  author={Liu, Y. and Jia, Y. and Geng, R. and Jia, J. and Gong, N. Z.},
  title={Formalizing and Benchmarking Prompt Injection Attacks and Defenses},
  booktitle={Proceedings of the 33rd USENIX Security Symposium},
  pages={1831--1847},
  year={2024}
}

@inproceedings{robey2025jailbreaking,
  author={Robey, A. and Ravichandran, Z. and Kumar, V. and Hassani, H. and Pappas, G. J.},
  title={Jailbreaking LLM-Controlled Robots},
  booktitle={2025 IEEE International Conference on Robotics and Automation},
  pages={11948--11956},
  year={2025},
  doi={10.1109/ICRA55743.2025.11128119}
}

@inproceedings{zhang2024mobile,
  author={Zhang, W. and Kong, X. and Dewitt, C. and Br{\"a}unl, T. and Hong, J. B.},
  title={A Study on Prompt Injection Attack Against LLM-Integrated Mobile Robotic Systems},
  booktitle={2024 IEEE 35th International Symposium on Software Reliability Engineering Workshops},
  pages={361--368},
  year={2024},
  doi={10.1109/ISSREW63542.2024.00103}
}

@article{shaikh2025prompts,
  author={Shaikh, A. and Varol, A. and Virkki, J.},
  title={From Prompts to Motors: Man-in-the-Middle Attacks on LLM-Enabled Vacuum Robots},
  journal={IEEE Access},
  volume={13},
  pages={137505--137513},
  year={2025},
  doi={10.1109/ACCESS.2025.3595424}
}

@article{jiang2025decomposition,
  author={Jiang, S. and Chen, X. and Xu, K. and Chen, L. and Ren, H. and Tang, R.},
  title={Decomposition, Synthesis, and Attack: A Multi-Instruction Fusion Method for Jailbreaking LLMs},
  journal={IEEE Internet of Things Journal},
  volume={12},
  number={8},
  pages={9420--9434},
  year={2025},
  doi={10.1109/JIOT.2025.3525741}
}

@inproceedings{fernandes2016smart,
  author={Fernandes, E. and Jung, J. and Prakash, A.},
  title={Security Analysis of Emerging Smart Home Applications},
  booktitle={2016 IEEE Symposium on Security and Privacy},
  pages={636--654},
  year={2016},
  doi={10.1109/SP.2016.44}
}

@inproceedings{jia2017contexiot,
  author={Jia, Y. J. and Chen, Q. A. and Wang, S. and Rahmati, A. and Fernandes, E. and Mao, Z. M. and Prakash, A.},
  title={ContexIoT: Towards Providing Contextual Integrity to Appified IoT Platforms},
  booktitle={Proceedings of the Network and Distributed System Security Symposium},
  year={2017},
  doi={10.14722/ndss.2017.23051}
}

@inproceedings{zhan2024injecagent,
  author={Zhan, Q. and Liang, Z. and Ying, Z. and Kang, D.},
  title={InjecAgent: Benchmarking Indirect Prompt Injections in Tool-Integrated Large Language Model Agents},
  booktitle={Findings of the Association for Computational Linguistics: ACL 2024},
  pages={10471--10506},
  year={2024},
  doi={10.18653/v1/2024.findings-acl.624}
}

@inproceedings{debenedetti2024agentdojo,
  author={Debenedetti, E. and Zhang, J. and Balunovi{\'c}, M. and Beurer-Kellner, L. and Fischer, M. and Tram{\`e}r, F.},
  title={AgentDojo: A Dynamic Environment to Evaluate Prompt Injection Attacks and Defenses for LLM Agents},
  booktitle={Advances in Neural Information Processing Systems},
  volume={37},
  note={Datasets and Benchmarks Track},
  year={2024},
  doi={10.52202/079017-2636}
}

@inproceedings{zhang2025asb,
  author={Zhang, H. and Huang, J. and Mei, K. and Yao, Y. and Wang, Z. and Zhan, C. and Wang, H. and Zhang, Y.},
  title={Agent Security Bench (ASB): Formalizing and Benchmarking Attacks and Defenses in LLM-Based Agents},
  booktitle={Proceedings of the International Conference on Learning Representations},
  year={2025}
}

@techreport{rose2020zero,
  author={Rose, S. and Borchert, O. and Mitchell, S. and Connelly, S.},
  title={Zero Trust Architecture},
  institution={National Institute of Standards and Technology},
  number={NIST Special Publication 800-207},
  year={2020},
  doi={10.6028/NIST.SP.800-207}
}

@inproceedings{chen2025struq,
  author={Chen, S. and Piet, J. and Sitawarin, C. and Wagner, D.},
  title={StruQ: Defending Against Prompt Injection with Structured Queries},
  booktitle={Proceedings of the 34th USENIX Security Symposium},
  pages={2383--2400},
  year={2025}
}

@inproceedings{nasr2026attacker,
  author={Nasr, M. and others},
  title={The Attacker Moves Second: Stronger Adaptive Attacks Bypass Defenses Against LLM Jailbreaks and Prompt Injections},
  booktitle={Proceedings of the 35th USENIX Security Symposium},
  pages={1467--1486},
  year={2026}
}

@inproceedings{russinovich2025crescendo,
  author={Russinovich, M. and Salem, A. and Eldan, R.},
  title={Great, Now Write an Article About That: The Crescendo Multi-Turn LLM Jailbreak Attack},
  booktitle={Proceedings of the 34th USENIX Security Symposium},
  pages={2421--2440},
  year={2025}
}

@inproceedings{zhang2017dolphin,
  author={Zhang, G. and Yan, C. and Ji, X. and Zhang, T. and Zhang, T. and Xu, W.},
  title={DolphinAttack: Inaudible Voice Commands},
  booktitle={Proceedings of the 2017 ACM SIGSAC Conference on Computer and Communications Security},
  pages={103--117},
  year={2017},
  doi={10.1145/3133956.3134052}
}

@inproceedings{mazeika2024harmbench,
  author={Mazeika, M. and others},
  title={HarmBench: A Standardized Evaluation Framework for Automated Red Teaming and Robust Refusal},
  booktitle={Proceedings of the 41st International Conference on Machine Learning},
  series={Proceedings of Machine Learning Research},
  volume={235},
  pages={35181--35224},
  year={2024}
}

\end{document}